\documentclass[conference,bookmarks=true,pagebackref=true,hidelinks]{IEEEtran}
\IEEEoverridecommandlockouts

\usepackage{graphicx}
\usepackage{textcomp}
\usepackage{tcolorbox}
\usepackage{pifont}
\usepackage{soul}
\usepackage{multirow}
\usepackage{float}
\usepackage{url}
\usepackage{balance}
\usepackage[utf8]{inputenc}
\usepackage{textgreek}
\usepackage{microtype}
\usepackage[numbered]{bookmark}
\usepackage{seqsplit}
\usepackage{newunicodechar,graphicx}
\usepackage[utf8]{inputenc}
\usepackage{balance} 
\usepackage{array}
\usepackage{standalone}

\usepackage{rotating}
\usepackage{makecell}
\usepackage{array}
\usepackage{ragged2e}
\usepackage{multirow}
\usepackage{colortbl}
\usepackage{hhline}
\usepackage{booktabs}
\usepackage{diagbox}

\usepackage{tabularx}

\usepackage{cite}

\usepackage{enumitem}
\setlist[itemize,enumerate]{noitemsep, topsep=0pt, leftmargin=1.0em}
\setlist{nolistsep}
\usepackage[utf8]{inputenc}
\usepackage{newunicodechar,graphicx}
\DeclareRobustCommand{\okina}{%
  \raisebox{\dimexpr\fontcharht\font`A-\height}{%
    \scalebox{0.8}{`}%
  }%
}
\newunicodechar{ʻ}{\okina}
\hypersetup{
  pdftitle={Identifier Naming in Computing Education: Students' Experiences and Practices},
  pdfauthor={Timothy Huo and Anthony Peruma and Christian D. Newman},
  pdfsubject={49th International Conference on Software Engineering - SEET Track},
  pdfkeywords={software engineering education, program comprehension, identifier names, icse}
}
\newcommand{\RQA}{\textbf{RQ1}: From a student's perspective, how is identifier naming taught, reinforced, and supported in classrooms?}

\newcommand{\RQB}{\textbf{RQ2}: How do students choose, use, and reason about identifier names in practice?}

\newcommand{\UHManoa}{{University of Hawaiʻi at Mānoa}}

\begin{document}

\title{Identifier Naming in Computing Education:\\ Students' Experiences and Practices}

\author{
    \IEEEauthorblockN{Timothy Huo}
    \IEEEauthorblockA{\textit{University of Hawaiʻi at Mānoa} \\
    Hawaiʻi, USA \\
    thuo@hawaii.edu}
       
    \and
    \IEEEauthorblockN{Anthony Peruma}
    \IEEEauthorblockA{\textit{University of Hawaiʻi at Mānoa} \\
    Hawaiʻi, USA \\
    peruma@hawaii.edu}

    \and
    \IEEEauthorblockN{Christian D. Newman}
    \IEEEauthorblockA{\textit{Rochester Institute of Technology} \\
    New York, USA \\
    cdnvse@rit.edu}
}
\IEEEaftertitletext{\vspace{-1\baselineskip}}
\maketitle

\begin{abstract}
  \textbf{\textit{Background:}} Identifier names are fundamental units of program comprehension that help communicate the purpose and functionality of variables, methods, and other code elements.   \textbf{\textit{Objective:}} Although prior work has examined the effects of name quality on program comprehension tasks and educators' beliefs and practices about naming, less is known about students' instructional experiences and naming practices. \textbf{\textit{Method:}} We conducted a mixed-methods survey of 110 undergraduate and graduate students enrolled in programming-related courses to examine how identifier naming is taught and supported and how students choose, interpret, and justify identifier names in practice.
  \textbf{\textit{Results:}} Course instructors generally emphasize identifier naming and usually require adherence to naming conventions, but feedback on naming quality is uncommon, and most students rarely seek instructor guidance. Students usually interpret unclear names through surrounding code and comments and favor meaningful, concise names, using single letters mainly for loop counters.
  \textbf{\textit{Conclusion:}} We envision our findings supporting teaching practices by encouraging educators to assess identifier names for clarity and purpose, provide proactive feedback, and use consistent examples, naming exercises, and peer reviews. 
\end{abstract}

\section{Introduction}
\label{sec:introduction}
Identifier names are crucial components of source code and represent a large part of the text within a codebase \cite{Deissenboeck2006}. These names serve as lexical tokens that uniquely identify entities such as classes, methods, and variables, helping developers understand and modify code \cite{Caprile2000,Lawrie2006,Schankin2018}. Research indicates that developers spend a considerable amount of time (58\%-70\%) on program comprehension tasks \cite{Xia2018,Minelli2015}, emphasizing the need for names that are readable and accurately reflect their purpose. 
Poorly chosen names can lead to lower code quality, poorer readability and maintainability, and fault-prone modules \cite{Kawamoto2012,Butler2009,Butler2010,Schankin2018}.
Yet choosing good names is challenging, as developers rarely use the same name for the same concept \cite{Feitelson2022} and frequently rename identifiers \cite{Peruma2020,Golubev2021}. Thus, good naming is a skill that must be learned.

Computing education plays a vital role in shaping early coding habits as students learn not only how to make programs function, but also how to evaluate and revise their code for readability, maintainability, and adherence to conventions \cite{Keuning2023,Techapalokul2017,Nurollahian2026,vanderWerf2024c}. It is therefore important that students learn why good identifier naming practices matter and what poor-quality names cost. Prior research on identifier naming in computing education includes controlled experiments with student participants on how name characteristics affect comprehension \cite{Scanniello2013,Beniamini2017,Mi2022}, analyses of instructional materials \cite{VanDerWerf2023,vanderWerf2024b}, investigations of educators' beliefs and practices \cite{vanderWerf2024,vanderWerf2022}, and interventions and tools for naming feedback \cite{Nascimento2020,Glassman2015,vanderWerf2024c}. These studies show that while educators agree that meaningful names are essential, they often expect students to learn naming on their own and rarely provide feedback \cite{vanderWerf2024,vanderWerf2022}. However, little is known about students' experiences with naming instruction and their reasoning behind the names they choose.

\subsection{Goal and Research Questions}
\label{sec:goal}
In this study, we conduct a mixed-methods survey with undergraduate and graduate students enrolled in programming-related courses. The goal of this work is to complement educator-focused research on identifier naming with the students' perspective. Specifically, we aim to understand how identifier naming is taught, reinforced, and supported, and how students choose, interpret, and justify identifier names in practice. We envision our findings supporting educators in how they teach and provide feedback on identifier naming. We aim to address the following research questions (RQs):

\vspace{1mm}
\noindent\textbf{\RQA} This RQ examines how students learn about identifier naming. Specifically, we investigate, from the student's perspective, the extent to which instructors emphasize identifier naming, the feedback they provide on name quality, the extent to which assignments require adherence to naming conventions, and how often students seek guidance on naming decisions. The findings aim to identify gaps between the recognized importance of identifier naming and its actual treatment in educational settings, highlighting areas for pedagogical improvement.

\vspace{1mm}
\noindent\textbf{\RQB} This RQ investigates students’ identifier naming practices and decision-making processes, including their use of single-character identifiers, type information in names, and strategies for interpreting ambiguous names. Understanding the rationale behind these naming decisions provides insight into student practices that may require targeted interventions to improve their naming and comprehension skills.

\subsection{Contributions}
This study makes the following contributions: 
\begin{itemize}
    \item \textbf{A student-centered perspective on identifier naming education.} We characterize how naming is emphasized, reinforced through feedback, and required in coursework from the perspective of 110 university students.
    \item \textbf{Empirical insights into students' identifier naming and evaluation practices.} We examine how students choose, interpret, and evaluate identifier names, including their use of context, type information, and single-character identifiers.
    \item \textbf{Actionable advice.} Through our implications, we offer guidance for educators, researchers, and tool builders to better support students with identifier naming practices.
    \item \textbf{A publicly available research artifact.} We make available the survey instrument, anonymized responses, codebook, and analysis materials to support replication and further research.
\end{itemize}

\section{Related Work}
\label{sec:relatedwork}
This section focuses on human-subject studies that investigate identifier naming with students, educators, and developers.

\noindent\textbf{Impact of Identifier Name Length.} 
Lawrie et al. \cite{Lawrie2006} investigated the impact of single letters, abbreviations, and full words on source code comprehension with 128 participants (96 professionals and 32 students). Full-word identifiers generally improve comprehension, though abbreviations were equally effective in some cases, especially for female participants. Additionally, work experience and education increased confidence in understanding code but did not improve the ability to describe its functionality. Hofmeister et al. \cite{Hofmeister2019} found that 72 professional C\# developers located defects about 19\% faster with words than with letters or abbreviations. Schankin et al. \cite{Schankin2018} found that 88 Java developers detected semantic defects 14\% faster with descriptive compound names, but only among the more experienced developers. In a study with 49 students, Scanniello and Risi \cite{Scanniello2013} examined the impact of abbreviated identifier names on fault detection and resolution and found no significant differences in fault identification, fixing, or task completion time between abbreviated and full-word identifiers. Beniamini et al. \cite{Beniamini2017} found no significant difference when 56 students modified code containing some single-letter variables, yet 71–82\% preferred the longer-name versions. Their repository mining showed that single letters make up 9–20\% of names in C, Java, and Perl, and a survey showed that letters such as i, j, and k carry conventional meanings. Avidan and Feitelson \cite{Avidan2017} conducted an experiment with 9 developers to compare code comprehension between meaningful variable names and meaningless single-letter names. Their findings indicated that meaningful names improve comprehension, particularly for parameter names, while misleading names can hinder understanding more than meaningless ones.

\noindent\textbf{Identifier Style and Reading Behavior.}
Binkley et al. \cite{Binkley2009} studied 135 participants and found that camelCase led to higher accuracy regardless of training, with trained individuals recognizing camelCase faster than underscores. Conversely, Sharif and Maletic \cite{Sharif2010}, in an eye-tracking study with 15 participants, reported no accuracy differences but noted that underscores were recognized more quickly and required less visual effort. Similarly, Sharafi et al. \cite{Sharafi2012} analyzed 24 students and found no significant differences in accuracy, time, or visual effort between the two styles or genders. Salviulo and Scanniello \cite{Salviulo2014} observed 18 computer science students and 12 young developers working on a Java application, and found both groups valued meaningful identifiers, but professionals focused more on identifiers, while students prioritized comments.

\noindent\textbf{How Names Are Chosen.} 
Feitelson et al. \cite{Feitelson2022} asked 334 developers and students to name variables for given scenarios, and observed that the median probability of two people choosing the same name was 6.9\%, but most names were understood by others, and experienced developers used longer, multi-word names. Mi et al. \cite{Mi2022} studied 341 students to investigate how they choose variable names. The study found that the number of words and letters included in names increased with grade level. In a survey of 1,162 developers, Alsuhaibani et al. \cite{Alsuhaibani2021} report strong agreement on method naming standards, including consistent naming styles, the use of dictionary terms and full words, and avoiding slang, idioms, and ambiguous abbreviations. Gresta et al. \cite{Gresta2023} mined 2.6 million identifiers from 80 projects and surveyed 52 developers. Of the respondents, 23\% frequently named variables after their type, 15\% frequently added the type name as an affix, and 26.9\% occasionally used arbitrary single letters like `i' or `j'.

\noindent\textbf{Naming in Computing Education.} 
Interviewing teachers of introductory Python courses, van der Werf et al. \cite{vanderWerf2022,vanderWerf2024} found that while these educators recognized the importance of meaningful, clear variable names, they disagreed on what constitutes a good variable name, including the use of single letters and abbreviations. Most educators do not grade variable names but agree that good naming aids understanding of programming concepts and that stronger students usually use better naming practices. Additionally, secondary education teachers are more likely to actively teach about good naming practices, while university instructors expect students to learn independently. An analysis of 17 introductory MOOCs \cite{VanDerWerf2023} found that the ``box'' analogy is commonly used to describe variables as mere containers for storing values, often neglecting aspects like memory and flexibility. Further, syntax rules and conventions are covered more often than meaningful names. An analysis of 13 introductory Scratch and Python textbooks \cite{vanderWerf2024b} found naming taught similarly inconsistently. Nascimento et al. \cite{Nascimento2020} introduced IQCheck, a tool that gives students feedback on code identifier names, and report that 51.7\% of students improved their identifiers based on the feedback. Glassman et al. \cite{Glassman2015} introduced Foobaz, a tool that allows teachers to provide personalized feedback on variable names in MOOC submissions. They found that Foobaz helps instructors efficiently deliver personalized feedback and quizzes at scale. In a workshop designed to promote deliberate variable naming, van der Werf et al. \cite{vanderWerf2024c} found that 27 students valued descriptive names but often preferred vague or short alternatives.

\noindent\textbf{\textit{Positioning of This Study:}} Prior studies have examined the effects of identifier naming on program comprehension, how names are chosen, analyses of instructional materials, and educators' beliefs and practices. These studies highlight that students are expected to learn naming by example and are rarely assessed on it  \cite{vanderWerf2024}, but they do not explore students’ experiences of such instruction.
To our knowledge, no study has surveyed students at scale about how naming is taught, reinforced, and assessed in their courses. Through a single mixed-methods survey, our work extends educator-focused findings by examining students' perceptions of instructional emphasis, feedback, and naming requirements, and guidance-seeking (RQ1). Additionally, we examine students' reported naming practices, the context-dependent decisions they make, and the rationales behind their naming actions (RQ2), revealing how often classroom instruction influences these practices.

\section{Study Design}
\label{sec:method}

\begin{table*}[t]
\centering
\caption{Survey questions included in the study. The full questionnaire, including response options, is available at: \cite{ArtifactPackage}.}
\vspace{-3mm}
\label{table:survey}
\arrayrulecolor{black}
\begin{tabular}{|>{\RaggedLeft\hspace{0pt}}m{0.04\linewidth}|>{\hspace{0pt}}m{0.623\linewidth}|>{\hspace{0pt}}m{0.075\linewidth}|>{\hspace{0pt}}m{0.102\linewidth}|>{\Centering\hspace{0pt}}m{0.056\linewidth}|} 
\hline
\multicolumn{1}{|>{\Centering\hspace{0pt}}m{0.04\linewidth}|}{\textbf{No.}} & \multicolumn{1}{>{\Centering\hspace{0pt}}m{0.623\linewidth}|}{\textbf{Survey Question} (all questions require a response)}                                                                      & \multicolumn{1}{>{\Centering\hspace{0pt}}m{0.075\linewidth}|}{\textbf{Type}} & \multicolumn{1}{>{\Centering\hspace{0pt}}m{0.102\linewidth}|}{\textbf{Notes}} & \textbf{Area}                                                                                                             \\ 
\hline
\rowcolor[rgb]{0.961,0.824,0.824} 1                                         & Do
  you consent to participate in this study?                                                                                                                                                  & Yes/No                                                                       & End survey if ``No"                                                            & \begin{sideways}\textbf{Consent}\phantom{x}\end{sideways}                                                                          \\ 
\hline
\rowcolor[rgb]{0.639,0.8,0.855} 2                                           & What best describes your gender?                                                                                                                                                                & Single-Choice                                                                & Includes ``Other''
  free-text option                                           & {\cellcolor[rgb]{0.639,0.8,0.855}}                                                                                        \\ 
\hhline{|---->{\arrayrulecolor[rgb]{0.639,0.8,0.855}}->{\arrayrulecolor{black}}|}
\rowcolor[rgb]{0.639,0.8,0.855} 3                                           & What
  best describes your ethnicity?                                                                                                                                                           & Multi-Choice                                                                 & Includes ``Other''
  free-text option                                           & {\cellcolor[rgb]{0.639,0.8,0.855}}                                                                                        \\ 
\hhline{|---->{\arrayrulecolor[rgb]{0.639,0.8,0.855}}->{\arrayrulecolor{black}}|}
\rowcolor[rgb]{0.639,0.8,0.855} 4                                           & What
  is your current academic year?                                                                                                                                                           & Single-Choice                                                                & Includes ``Other''
  free-text option                                           & {\cellcolor[rgb]{0.639,0.8,0.855}}                                                                                        \\ 
\hhline{|---->{\arrayrulecolor[rgb]{0.639,0.8,0.855}}->{\arrayrulecolor{black}}|}
\rowcolor[rgb]{0.639,0.8,0.855} 5                                           & What is your primary field of study/major?                                                                                                                                                      & Single-Choice                                                                & Includes ``Other''
  free-text option                                           & {\cellcolor[rgb]{0.639,0.8,0.855}}                                                                                        \\ 
\hhline{|---->{\arrayrulecolor[rgb]{0.639,0.8,0.855}}->{\arrayrulecolor{black}}|}
\rowcolor[rgb]{0.639,0.8,0.855} 6                                           & How many years of experience in the software industry do you have? (this
  includes internships)                                                                                                & Single-Choice                                                                &                                                                               & \multirow{-12}{1\linewidth}{\hspace{0pt}{\cellcolor[rgb]{0.639,0.8,0.855}}\Centering{}\begin{sideways}\textbf{Demographics}\end{sideways} }  \\ 
\hline
\rowcolor[rgb]{0.973,0.969,0.729} 7                                         & What
  is your preferred resource for help with coding standards?                                                                                                                               & Single-Choice                                                                & Includes ``Other''
  free-text option                                           & {\cellcolor[rgb]{0.973,0.969,0.729}}                                                                                      \\ 
\hhline{|---->{\arrayrulecolor[rgb]{0.973,0.969,0.729}}->{\arrayrulecolor{black}}|}
\rowcolor[rgb]{0.973,0.969,0.729} 8                                         & Have your professors or
  instructors emphasized the importance of choosing appropriate identifier
  names in your programming assignments and projects?                                        & Single-Choice                                                                &                                                                               & {\cellcolor[rgb]{0.973,0.969,0.729}}                                                                                      \\ 
\hhline{|---->{\arrayrulecolor[rgb]{0.973,0.969,0.729}}->{\arrayrulecolor{black}}|}
\rowcolor[rgb]{0.973,0.969,0.729} 9                                         & How frequently do you
  receive feedback from your professors or instructors regarding the quality of
  your identifier names in your code?                                                     & Single-Choice                                                                &                                                                               & {\cellcolor[rgb]{0.973,0.969,0.729}}                                                                                      \\ 
\hhline{|---->{\arrayrulecolor[rgb]{0.973,0.969,0.729}}->{\arrayrulecolor{black}}|}
\rowcolor[rgb]{0.973,0.969,0.729} 10                                        & How frequently, in your
  programming assignments, are you required to adhere to specific naming
  conventions or guidelines for identifier names?                                              & Single-Choice                                                                &                                                                               & {\cellcolor[rgb]{0.973,0.969,0.729}}                                                                                      \\ 
\hhline{|---->{\arrayrulecolor[rgb]{0.973,0.969,0.729}}->{\arrayrulecolor{black}}|}
\rowcolor[rgb]{0.973,0.969,0.729} 11                                        & How often do you seek
  guidance or clarification from your professors or instructors regarding the
  choice of identifier names in your code?                                                  & Single-Choice                                                                &                                                                               & \multirow{-9}{1\linewidth}{\hspace{0pt}{\cellcolor[rgb]{0.973,0.969,0.729}}\Centering{}\begin{sideways}\textbf{RQ1}\end{sideways} }  \\ 
\hline
\rowcolor[rgb]{0.922,0.839,0.984} 12                                        & When encountering poor quality or unclear identifier names in
  code, what steps do you typically take to understand their meaning or
  purpose?~                                               & Ranking                                                                   & Includes ``Other''
  free-text option                                          & {\cellcolor[rgb]{0.922,0.839,0.984}}                                                                                      \\ 
\hhline{|---->{\arrayrulecolor[rgb]{0.922,0.839,0.984}}->{\arrayrulecolor{black}}|}
\rowcolor[rgb]{0.922,0.839,0.984} 13                                        & Do you typically include the identifier type in its name to
  provide additional context?                                                                                                       & Single-Choice                                                                &                                                                               & {\cellcolor[rgb]{0.922,0.839,0.984}}                                                                                      \\ 
\hhline{|---->{\arrayrulecolor[rgb]{0.922,0.839,0.984}}->{\arrayrulecolor{black}}|}
\rowcolor[rgb]{0.922,0.839,0.984} 14                                        & Please let us know the rationale for your above answer.                                                                                                                                         & Free-Text                                                                    &                                                                               & {\cellcolor[rgb]{0.922,0.839,0.984}}                                                                                      \\ 
\hhline{|---->{\arrayrulecolor[rgb]{0.922,0.839,0.984}}->{\arrayrulecolor{black}}|}
\rowcolor[rgb]{0.922,0.839,0.984} 15                                        & When working with loops or
  similar constructs, such as iterators, do you typically use single character
  identifiers (e.g., ``i'', ``j'', ``k'') to hold the
  value of the incremental variables? & Single-Choice                                                                &                                                                               & {\cellcolor[rgb]{0.922,0.839,0.984}}                                                                                      \\ 
\hhline{|---->{\arrayrulecolor[rgb]{0.922,0.839,0.984}}->{\arrayrulecolor{black}}|}
\rowcolor[rgb]{0.922,0.839,0.984} 16                                        & Please let us know the rationale for your above answer.                                                                                                                                         & Free-Text                                                                    &                                                                               & {\cellcolor[rgb]{0.922,0.839,0.984}}                                                                                      \\ 
\hhline{|---->{\arrayrulecolor[rgb]{0.922,0.839,0.984}}->{\arrayrulecolor{black}}|}
\rowcolor[rgb]{0.922,0.839,0.984} 17                                        & Excluding~ incremental
  variables in loops, do you typically use single character identifiers for
  identifier names?~~                                                                        & Single-Choice                                                                &                                                                               & {\cellcolor[rgb]{0.922,0.839,0.984}}                                                                                      \\ 
\hhline{|---->{\arrayrulecolor[rgb]{0.922,0.839,0.984}}->{\arrayrulecolor{black}}|}
\rowcolor[rgb]{0.922,0.839,0.984} 18                                        & Please let us know the rationale for your above answer.                                                                                                                                         & Free-Text                                                                    &                                                                               & {\cellcolor[rgb]{0.922,0.839,0.984}}                                                                                      \\ 
\hhline{|---->{\arrayrulecolor[rgb]{0.922,0.839,0.984}}->{\arrayrulecolor{black}}|}
\rowcolor[rgb]{0.922,0.839,0.984} 19                                        & How do you approach the
  task of choosing identifier names for your code?                                                                                                                      & Free-Text                                                                    &                                                                               & {\cellcolor[rgb]{0.922,0.839,0.984}}                                                                                      \\ 
\hhline{|---->{\arrayrulecolor[rgb]{0.922,0.839,0.984}}->{\arrayrulecolor{black}}|}
\rowcolor[rgb]{0.922,0.839,0.984} 20                                        & What steps do you take to
  ensure your identifier names are self-explanatory and intuitive to others who
  have access to your code?                                                           & Free-Text                                                                    &                                                                               & \multirow{-12}{1\linewidth}{\hspace{0pt}{\cellcolor[rgb]{0.922,0.839,0.984}}\Centering{}\begin{sideways}\textbf{RQ2}\end{sideways} }  \\ 
\hline
\end{tabular}
\end{table*}
This section details the survey design, participant recruitment process, and response analysis methodology. Our study follows established survey guidelines \cite{Kitchenham2002, kasunic2005designing, MOLLERI2020}, ensuring systematic and transparent reporting throughout participant selection, data collection, and analysis. As this study involves human subjects, we obtained approval from the Institutional Review Board at the \UHManoa. 
After piloting the survey, we administered it over one month, yielding 110 valid responses.

\subsection{Survey Design}
We conducted a cross-sectional survey using convenience sampling to collect quantitative and qualitative data from students via an online questionnaire hosted on Qualtrics \cite{qualtrics}. The survey included 20 questions covering consent, demographics, and naming experience, formatted as single-choice, multiple-choice, ranking, and open-ended; all questions required a response. Table \ref{table:survey} lists the questions.

Following survey design guidelines \cite{Kitchenham2002,kasunic2005designing,linaaker2015guidelines}, we based the survey questions on prior work.  Questions \#7--\#11 draw on studies that examine how educators and courses teach and give feedback on naming \cite{VanDerWerf2023,vanderWerf2024b,vanderWerf2024,vanderWerf2022,Nascimento2020,Glassman2015}; however, we examine it from a student’s perspective. Question \#12 references studies showing how misleading names affect developer interpretation \cite{Avidan2017, Salviulo2014}. Questions \#13--\#18 address two specific, but contested naming practices, type information in names and single-letter names \cite{Lawrie2006,Beniamini2017,Hofmeister2019,Gresta2023,Alsuhaibani2021}, while questions \#19--\#20 focus on name construction and evaluation \cite{Feitelson2022,Mi2022,vanderWerf2024c}. Together, these questions examine students' instructional experiences, naming practices, and reasoning.

\subsection{Pilot Run}
Following best practices \cite{Kitchenham2002, linaaker2015guidelines}, we conducted a pilot run by contacting six Computer Science students (3 undergraduates and 3 graduates) enrolled at the \UHManoa. Participants provided feedback on the clarity, logical flow, and general readability of the survey. Based on this feedback, we refined the questionnaire by removing redundant questions and reordering others. We discarded the pilot-run responses and did not ask these participants to retake the finalized survey.

\subsection{Sampling Strategy and Recruitment}
We used convenience sampling \cite{Baltes2022} to recruit undergraduate and graduate students enrolled in computing-related courses, ensuring a suitable participant pool. This method allowed us to gather insights from individuals with a foundational understanding of programming concepts. 
We recruited participants through in-class announcements, referrals, and posts on student computing clubs' social media channels. Participation was voluntary, and some instructors offered extra credit, but no monetary incentives. For courses offering extra credit, participants were informed that course instructors did not have access to individual survey responses.
Participants could complete the survey in person or remotely via video conferencing, with an investigator present for the duration of the survey session to answer procedural questions. Investigators did not observe individual responses or influence answers.

Before starting the questionnaire, participants were informed of the study's purpose and asked to acknowledge an informed consent form. This form stated that participation was voluntary, responses would remain anonymous and used solely for research, and participants could withdraw at any time without affecting extra credit, if applicable. These assurances were intended to encourage participants to answer honestly and accurately. Upon providing consent, participants received a URL directing them to the online survey. A total of 110 participants completed the survey and answered all survey questions; thus, no responses were discarded. These 110 responses make up the dataset used to address our RQs. Because we could not determine how many students were exposed to recruitment materials, we could not calculate the response rate.

\subsection{Data Analysis}
We analyzed the data using a mixed-methods approach that combined quantitative and qualitative techniques \cite{wagner2020challenges}. 

For the quantitative analysis, we calculated descriptive statistics for the closed-ended questions. For RQ1, we used Spearman's rank correlation to examine the associations of instructor emphasis (Q8) and feedback frequency (Q9) with students' guidance-seeking frequency (Q11). We also conducted an exploratory analysis of the association between undergraduate academic standing and guidance-seeking using Fisher's exact test, reporting the odds ratio with a 95\% confidence interval. In RQ 2, for the ranking question (Q12), we used the Borda Count method \cite{Saari2023} to analyze ranked preference data.  

For the qualitative analysis, we conducted a thematic analysis of open-ended responses following a structured process: familiarization, coding, theme identification, refinement, definition, and final analysis \cite{Braun2006}. Free-text responses were manually analyzed to identify recurring patterns and themes, using individual participant responses as the unit of analysis. Multiple themes could be assigned to each response, so theme frequencies may exceed the number of participants. Two authors with software engineering research experience independently coded responses, documented emerging themes, and iteratively refined the coding scheme. Disagreements were resolved through discussion until consensus was reached, rather than by calculating inter-rater reliability. This negotiation approach is recognized as effective for ensuring coding quality in qualitative research \cite{Armstrong1997,Campbell2013}.

\section{Results}
\label{sec:results}
In this section, we present our study results, beginning with participant demographics before addressing our RQs. 

\subsection*{\textbf{Participant Demographics}}
To understand our participants' backgrounds, we gathered non-identifying demographic information through survey questions \#2 to \#6. Following best practices \cite{kasunic2005designing}, we placed these fact-based questions at the beginning of the survey, as they are generally simpler to answer before the more detailed questions.

Out of 110 participants, 61 (55.45\%) identified as male, 46 (41.82\%) as female, one as non-binary, one selected another gender identity, and one preferred not to disclose their gender. 
For ethnicity, as participants could select multiple racial/ethnic categories, 64 identified as Asian only, 20 as White/Caucasian only, and 26 selected multiple or other categories.

Regarding academic standing, 90 participants were undergraduates (44 first-year, 22 second-year, 10 third-year, 14 fourth-year) and 20 were graduate students. Most (96 participants) were enrolled in computing-related programs, while others majored in fields such as mechanical, civil, and electrical engineering, business, mathematics, and cinematic arts. Finally, when asked about their prior software engineering industry experience, 46 (41.82\%) had none, 43 (39.09\%) had less than a year, 17 (15.45\%) had one to two years, three had three to five years, and one had six to ten years.

\noindent\textbf{\textit{Summary.}} From the demographic information, we observe that although all participants were drawn from a single academic institution, the sample comprises students with varied academic standing, disciplinary backgrounds, and levels of industry experience. The majority of participants were enrolled in computing-related disciplines, ensuring that their responses are relevant to the focus of this study. In addition, the large number of undergraduate students, many with little or no industry experience, provides insight into identifier-naming practices at early stages of computing education.

\subsection*{\RQA}   
This RQ examines student perceptions of instructional practices for identifier naming. Survey questions \#7 to \#11 provide insight into how identifier naming practices are taught and reinforced in the classroom, including the role of instructors in emphasizing naming conventions and providing feedback.  

\begin{table}
\centering
\caption{Preferred resources for coding standards.}
\vspace{-3mm}
\label{table:codingStandards}
\begin{tabularx}{\columnwidth}{|>{\raggedright\arraybackslash}X|r|}
\hline
\multicolumn{1}{|c|}{\textbf{Response}} &
\multicolumn{1}{c|}{\textbf{Count (\%)}} \\
\hline
University or school resources (e.g.,
  lectures, coursework, instructors) & 32 (29.09\%) \\
\hline
Online forums and communities (e.g.,
  Stack Overflow) & 28 (25.45\%) \\
\hline
Video tutorials or podcasts & 20 (18.18\%) \\
\hline
Official (organization or programming
  language) documentation & 10 (9.09\%) \\
\hline
Coding style guides & 9 (8.18\%) \\
\hline
Other & 6 (5.45\%) \\
\hline
Programming books & 3 (2.73\%) \\
\hline
Code review feedback & 2 (1.82\%) \\
\hline
\end{tabularx}
\end{table}

Starting with question \#7, as shown in Table \ref{table:codingStandards}, formal educational materials were the top choice, receiving 32 responses. However, informal, peer-driven resources such as online community forums (28 responses) and video tutorials or podcasts (20 responses) were also popular.  Participants cited official documentation, including coding style guides and programming books, less often. Further, three responses in the ``Other'' category mentioned AI tools like ChatGPT. This reliance on informal resources alongside formal materials suggests that participants value interactive, accessible sources of guidance, such as online communities and AI tools, that lets them learn at their own pace.  

\begin{figure}
    \centering
    \includegraphics[width=1\linewidth]{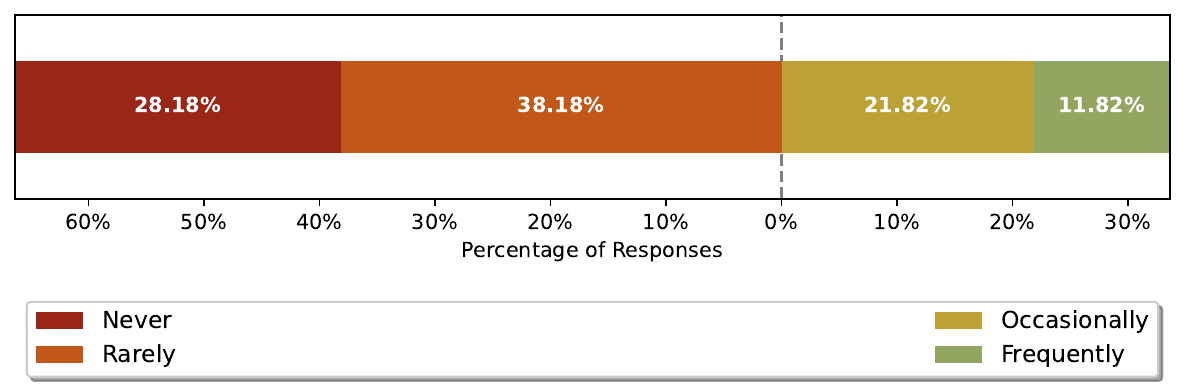}
    \vspace{-7.5mm}
    \caption{Feedback frequency on identifier name quality.}
    \label{Figure:likert_namefeedback}
\end{figure}

Next, question \#8 asks participants if their professor/instructor emphasizes the importance of meaningful identifier names. Participants responded ``Sometimes'' 58 times, ``Always'' 43 times, and ``No'' nine times. This dominance of ``Sometimes'' over ``Always'' suggests inconsistent integration of identifier naming principles across the curriculum. Regarding feedback on identifier names (question \#9), as shown in Figure \ref{Figure:likert_namefeedback}, only 13 participants (11.82\%) reported frequently receiving feedback from their professor/instructor on the quality of identifier names in their code. These responses suggest that while naming conventions are discussed conceptually in courses, actual feedback or assessment remains limited.

\begin{figure}
    \centering
    \includegraphics[width=1\linewidth]{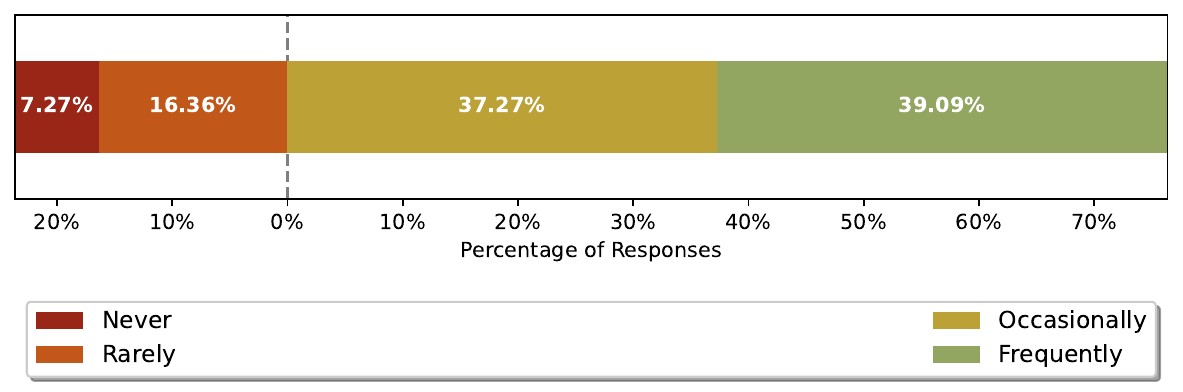}
    \vspace{-7.5mm}
    \caption{Adherence to naming conventions in assignments.}
    \label{Figure:likert_adhereConvention}
\end{figure}

\begin{figure}
    \centering
    \includegraphics[width=1\linewidth]{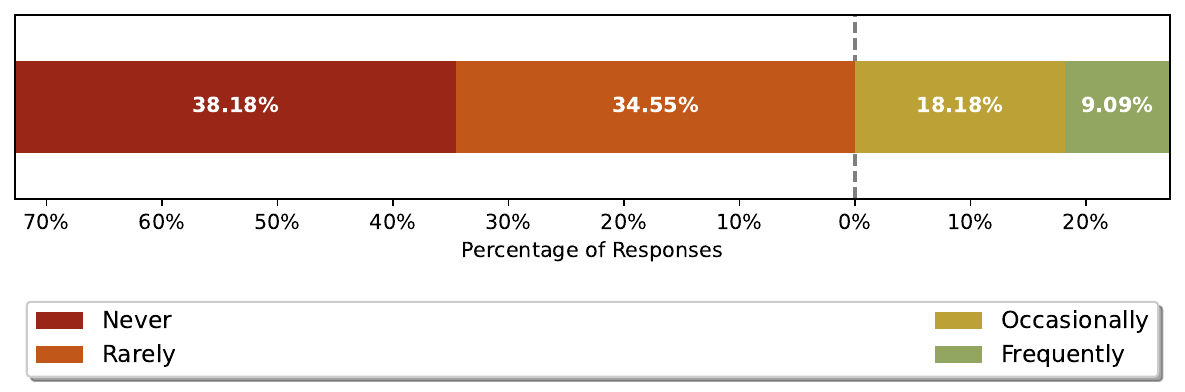}
    \vspace{-7.5mm}
    \caption{Frequency of students seeking seeking naming guidance.}
    \label{Figure:likert_seekGuidance}
\end{figure}

As shown in Figure \ref{Figure:likert_adhereConvention}, responses to question \#10, which addresses adherence to naming conventions and guidelines in assignments, reveal that participants are generally expected to follow standard naming conventions in their programming tasks. Specifically, 26 participants reported rarely or never being required to follow naming conventions, while 43 and 41 participants (i.e., 76.36\%) indicated they are required to follow these conventions frequently and occasionally, respectively. Finally, question \#11 examines the extent to which participants seek guidance from their instructor regarding their choice of names in their code. As shown in Figure \ref{Figure:likert_seekGuidance}, 72.73\% of participants either never (42 responses) or rarely (38 responses) ask their instructor for guidance about identifier naming.

To help students improve their naming practices, educators should actively engage with them on this topic and provide feedback on their naming choices \cite{vanderWerf2024}. Hence, to better understand how instructional context may influence this behavior, we examine the relationship between instructors' emphasis on identifier naming (question \#8) and their feedback on the quality of identifier names (question \#9) with participants' likelihood of seeking guidance on naming choices (question \#11). Understanding this relationship can help educators improve their identifier naming teaching methods. Therefore, we conducted a Spearman's rank correlation test. 

In our first analysis, which examined the relationship between instructor emphasis and participants seeking guidance, we found a statistically significant outcome. Specifically, the Spearman's test indicated a moderate positive correlation ($\rho_s = 0.367$, $n = 110$, $p < .001$).
Our second analysis showed a significant relationship between instructor feedback and participants seeking guidance, with a moderate positive Spearman correlation ($\rho_s = 0.405$, $n = 110$, $p < .001$).

These findings indicate that instructional emphasis and feedback on naming are positively associated with how often participants seek guidance. However, since the data are cross-sectional and self-reported, we cannot establish the direction of these associations; i.e., whether instructor actions cause participants to seek help or if participants who ask for assistance get more feedback. These results suggest a connection but do not establish the direction of these relationships.

Our final analysis for this RQ examines the relationship between undergraduate participants' class standing (i.e., their academic year) and their tendency to seek guidance on names.
We constructed a 2×2 contingency table among undergraduate participants by grouping first- and second-year participants as ``Underclassmen'' and third- and fourth-year participants as ``Upperclassmen'' (see Table \ref{table:contingency_rq1}). We combined the ``Never'' and ``Rarely'' responses into a ``Passive'' category and the ``Occasionally'' and ``Frequently'' responses into an ``Active'' category. Underclassmen had higher observed odds of actively seeking guidance (OR = 2.03, 95\% CI: [0.671, 6.153]), but this was not statistically significant (Fisher's exact test, $p = 0.303$). Thus, we found no statistically significant association between academic standing and guidance-seeking in our sample.

\begin{table}
\centering
\caption{Contingency table of class standing and guidance-seeking 
behavior on identifier naming.}
\vspace{-3mm}
\label{table:contingency_rq1}
\renewcommand{\tabularxcolumn}[1]{m{#1}}
\begin{tabularx}{\columnwidth}{|X|
    >{\centering\arraybackslash}m{0.20\columnwidth}|
    >{\centering\arraybackslash}m{0.20\columnwidth}|}
\hline
\diagbox[width=\dimexpr\linewidth+2\tabcolsep\relax]
    {\textbf{Standing}}{\textbf{Guidance}} 
    & \textbf{Active} & \textbf{Passive} \\
\hline
Underclassmen & 23 & 43 \\
\hline
Upperclassmen & 5 & 19 \\
\hline
\end{tabularx}
\end{table}

\begin{tcolorbox}[top=0.5pt,bottom=0.5pt,left=1pt,right=1pt]
\textbf{RQ1 Summary.}
Participants generally reported that instructors emphasized identifier naming at least sometimes and that naming conventions were commonly required in assignments. However, frequent feedback on identifier name quality was relatively uncommon, and most participants rarely or never sought instructor guidance about naming. Reported instructional emphasis and feedback were positively associated with guidance-seeking frequency. We did not find statistically significant evidence of a difference in guidance-seeking between undergraduate academic-standing groups.
\end{tcolorbox}

\subsection*{\RQB}   
While RQ1 focused on instructional support for identifier naming, RQ2 examines students' reported identifier-naming practices and the reasoning behind their decisions. Through survey questions \#12 to \#20, RQ2 investigates: (1) how students approach understanding poorly named identifiers; (2) their use of type information in names and single-character names; and (3) the strategies they use when choosing and evaluating names. To address these aspects, we divide RQ2 into three sub-RQs.

\vspace{0.6ex}%
\noindent\textit{\textbf{RQ2.1} What strategies do students prefer for understanding unclear identifier names?}\par
\vspace{0.3ex}%
\noindent

To analyze the ranking-based responses for question \#12, we employed a weighted rank scoring approach based on the Borda count method \cite{Saari2023}, which has been used in prior software engineering research to analyze ranked survey data \cite{Peruma2024Assert}. Each participant’s ranking was converted into weighted scores using a linearly decreasing scale, with the highest-ranked option (rank 1) receiving the most points and lower-ranked options receiving proportionally fewer. These scores were aggregated across 110 participants to determine overall preference rankings for each strategy. Additionally, we calculated the proportion of participants who ranked each action first and last to identify preferred and avoided strategies.

Table \ref{table:ranking} presents the ranked strategies participants use to comprehend poor-quality identifier names along with their aggregated scores. The results show a strong preference for context-based strategies over external resources or experimentation. The top two approaches, reviewing surrounding code context and comments, account for about 77\% of all first-choice rankings. Additionally, the weighted scores reveal a preference hierarchy, with reviewing surrounding code receiving a weighted Borda score nearly twice that of seeking assistance.  
This suggests participants favor self-directed problem-solving strategies and prioritize information embedded in the codebase as their primary means of understanding unclear identifiers. Strategies that require deeper reasoning, such as tracing execution or consulting documents, rank in the middle, with only about 7\% of participants choosing each as a first step. This pattern indicates that while participants value analytical reasoning, they typically use it only after an initial inspection rather than as their default approach. Finally, although the ``Other'' option was selected infrequently and often ranked last, an analysis of the accompanying free-text responses revealed reliance on ChatGPT (4 responses), seeking help from peers (2 responses), and giving up (3 responses).

\begin{table}
\centering
\caption{Ranked strategies employed by participants for comprehending poor-quality identifier names. }
\vspace{-3mm}
\label{table:ranking}
\resizebox{\columnwidth}{!}{%
\begin{tabular}{|p{0.35\linewidth}|rr|r|}
\hline
\multicolumn{1}{|c|}{\multirow{2}{*}{\textbf{Action}}} & \multicolumn{2}{c|}{\textbf{Score}} & \multicolumn{1}{c|}{\multirow{2}{*}{\textbf{Rank}}} \\ \cline{2-3}
\multicolumn{1}{|c|}{} & \multicolumn{1}{c|}{\textbf{Weighted}} & \multicolumn{1}{c|}{\textbf{Normalized}} & \multicolumn{1}{c|}{} \\ \hline
Review surrounding code context & \multicolumn{1}{r|}{658} & 0.855 & 1 \\ \hline
Review surrounding comments & \multicolumn{1}{r|}{627} & 0.814 & 2 \\ \hline
Analyze the code logic by tracing execution paths and examining control flow & \multicolumn{1}{r|}{487} & 0.632 & 3 \\ \hline
Consult relevant documentation or project resources & \multicolumn{1}{r|}{427} & 0.555 & 4 \\ \hline
Experiment with code modifications to observe its behavior & \multicolumn{1}{r|}{381} & 0.495 & 5 \\ \hline
Seek assistance from colleagues or online developer communities & \multicolumn{1}{r|}{331} & 0.430 & 6 \\ \hline
Other & \multicolumn{1}{r|}{169} & 0.219 & 7 \\ \hline
\end{tabular}%
}
\end{table}

\vspace{0.6ex}%
\noindent\textit{\textbf{RQ2.2} How and why do students use type information and single-character identifiers?}\par
\vspace{0.3ex}%
\noindent

The use of type information in identifier names is debated for its impact on program comprehension; while it can help developers understand an identifier's purpose, it may also add redundancy and cause confusion if the names do not match the actual types \cite{Alsuhaibani2021,Avidan2017,Deissenboeck2006,Gresta2023}. Hence, we use survey questions \#13 and \#14 to examine whether participants in our sample report including type information in their identifier names and the reasons behind this practice.  

The results from \#13 show varied responses: only 23 participants (20.91\%) answered ``Yes'' (i.e., they typically use type information in identifier names), 41 (37.27\%) answered ``No'', and the largest group, 46 participants (41.82\%), answered ``Sometimes''. We conducted a thematic analysis of the free-text responses to \#14 and identified several themes for each \#13 option. We present only the two most frequent themes due to space constraints; the complete list is in our artifact package.

\begin{itemize}
    \item \textbf{Reasons for answering \textit{``Yes''}:}
    \begin{itemize}
        \item\textbf{Enhanced Code Understanding.} This was the most mentioned reason, with 15 instances noted. Participants indicated that including data types in names provides immediate context for the data being manipulated and improves overall code organization, thereby reducing cognitive load during comprehension. For example, one participant stated,  ``\textit{It helps remove the guesswork and saves time from trying to understand what the process does},'' reflecting a comprehension-first approach that prioritizes clarity over brevity. 
        \item \textbf{Educational/Training Influence.} This was the second most mentioned reason, with four instances where participants adopted this practice due to their training, rather than out of a deliberate choice.
    \end{itemize}
    \item \textbf{Reasons for answering \textit{``Sometimes''}:}
    \begin{itemize}
        \item \textbf{Pragmatic/Personal Preference.} This theme was the most common, appearing 16 times. Participants describe their practice as intuitive and context-dependent. As seen in responses such as ``\textit{I believe it might be good practice, but I don't typically do it unless I see a clear reason to, as in I'm working with similar variable names of different types}'' and ``\textit{Depends on how lazy I am}.''
        \item \textbf{Complex Data Type Applicability.} This theme ranked second, with 10 instances. In these cases, participants selectively apply type prefixes to complex data structures (such as lists and dictionaries) but not to primitive types.
    \end{itemize}
    \item \textbf{Reasons for answering \textit{``No''}:}
    \begin{itemize}
        \item  \textbf{Redundancy with Type System.} This is the most common theme, with 18 instances. Participants argue that in typed languages, the type declaration already provides this information, making prefixes unnecessary duplication. As one participant remarked, ``\textit{It is typically repetitive since in many programming languages, the data type of the identifier is stated when it is defined},'' reflecting an efficiency-oriented view that prefers built-in language features over naming styles.
        \item The next three themes each occurred four times: \textbf{Semantic Inference from Name}, \textbf{Code Aesthetics \& Brevity}, and \textbf{Not Considered}. These themes reflect participants’ beliefs that well-chosen names naturally convey type information without explicit prefixes, that clean and concise code is preferred over explicit type information, and that they had not considered adopting this practice, respectively.
    \end{itemize}
\end{itemize}

Single-letter identifiers, such as \texttt{i}, \texttt{j}, and \texttt{k}, are frequently used in loops across many programming languages due to their conventional association with loop indices \cite{Butler2015,Miller_2021}. Because these letters carry shared, context-specific meanings, such names need not impair comprehension in short, conventional contexts \cite{Beniamini2017}. Questions \#15 and \#16 examine students' reported use of single-character identifiers for loop counters and their reasons for adopting or avoiding this practice. The responses indicate that using single-character loop identifiers was common among participants: 77 participants (70.0\%) answered ``Yes'', indicating that they typically use single-character identifiers for loop counters, 27 (24.55\%) answered ``Sometimes'', and six (5.45\%) answered ``No''.
Next, we analyzed free-text responses to \#16 and identified themes for each option in \#15. The top two themes are presented below.

\begin{itemize}
    \item \textbf{Reasons for answering \textit{``Yes''}:}
    \begin{itemize}
        \item \textbf{Efficiency and Brevity.} This theme appeared 31 times. Participants viewed single-character identifiers as concise, easy to use, and appropriate for temporary variables that function only as loop counters. For example, one participant noted they have ``\textit{little to no impact on the output of the function besides being a tool to iterate.}''
     
        \item \textbf{Educational Influence.} This theme occurred 22 times and reflects how classroom instruction influences participants' naming practices. As one participant explained, ``\textit{that is what we have been taught since my first class.}''
    \end{itemize}

    \item \textbf{Reasons for answering \textit{``Sometimes''}:}
        \begin{itemize} 
            \item \textbf{Complexity-Dependent.} This theme emerged eight times. Participants typically based their choice on the complexity of the loops. They preferred using single-character identifiers in simple or straightforward loops, while opting for more descriptive names as the code became more complex or involved specific data. One participant explained, ``\textit{If I'm working on more specified use cases that involve more specific data, I would use more descriptive identifiers.}'' 
            
            \item \textbf{Context-Dependent.} This theme occurred seven times and captures how participants' choices depended on the iterator's role, the loop construct, or the development setting. For example, one participant used single characters when ``\textit{looping over indexes}'' but descriptive names when ``\textit{looping over objects in an array}.''
        \end{itemize}
\end{itemize}

The ``No'' option had six responses, with many lacking sufficient detail to form stable themes.

Prior research on identifier name length shows that code with short names, such as single-character names, can be harder to understand \cite{Lawrie2006,Beniamini2017,Butler2010}. Questions \#17 and \#18 complement questions \#15 and \#16 by examining participants' usage of single-character identifiers outside of loop-index contexts and their reasons for doing so. Unlike in loop contexts, participants appear to be more cautious when using single-character identifiers elsewhere. Specifically, 54 participants (49.09\%) answered ``No'', indicating that they do not typically use single-character identifiers outside loop-index contexts, 29 (26.36\%) answered ``Sometimes'', and 27 (24.55\%) answered ``Yes''. 
We analyzed free-text responses to \#18 and identified themes for each option in \#17, presenting the top two below.

\begin{itemize}
    \item \textbf{Reasons for answering \textit{``Yes''}:}
    \begin{itemize}
        \item\textbf{Efficiency, Brevity, and Simplicity.} This theme was mentioned 12 times, with participants emphasizing the reduced effort associated with shorter names. They described single-character names as \textit{``simple,''} \textit{``easy to use,''} and a \textit{``cleaner way to write code.''}  

        \item \textbf{Educational Influence and Coding Convention.} With nine occurrences, this theme reflects the influence of classroom programming instructions and perceived coding conventions. Responses include, \textit{``that’s just the way how I’m taught in class''} and \textit{``coding convention.''} 
    \end{itemize}
    
    \item \textbf{Reasons for answering \textit{``Sometimes''}:}
    \begin{itemize}
        \item \textbf{Context- and Complexity-Dependent Naming.} This theme occurs 13 times, reflecting that participants base their use of single-character names on the complexity and context of the surrounding code. They prefer short names when an identifier's purpose is obvious or the code is simple, but prefer more descriptive identifiers as complexity increases. As one participant explained, \textit{``For simple functions, I usually do... For more complex ones I tend to use more specific identifiers.'' }
        
        \item \textbf{Temporary, Short-Lived, and Exploratory Use.} With four occurrences, this theme reflects situations where the identifier would only be used briefly or within a limited context, such as when the code is temporary, short-lived, or experimental. As one participant explained, \textit{``I do single character names if I'm quickly testing a variable out or writing a very short program.''}
    \end{itemize}
    
    \item \textbf{Reasons for answering \textit{``No''}:}
    \begin{itemize}
        \item  \textbf{Descriptiveness and Semantic Meaning.} This theme occurs 26 times, indicating that participants value identifier names as a source of meaningful information within the code. They find single-character identifiers too vague or lacking in description, except in conventional contexts like loop counters. Instead, they prefer short, descriptive words that clearly convey the identifier's purpose. As one participant noted, \textit{``Single character identifiers usually don't tell anything about what's going on.''}

        \item \textbf{Readability, Comprehension, and Maintainability.} Closely related to the prior theme, this occurs 25 times and relates to the cognitive effort required to comprehend and maintain code. Participants report that single-character identifiers can cause confusion, make variables difficult to track, or require additional effort when reading or debugging code. For example, one participant stated, \textit{``I will end up forgetting what that variable is later on, never mind someone else trying to figure it out.''}
    \end{itemize}
\end{itemize}

\vspace{0.6ex}%
\noindent\textit{\textbf{RQ2.3} What strategies do students report using to choose identifier names and evaluate their understandability?}\par
\vspace{0.3ex}%
\noindent

While quantitative measures capture the characteristics and ultimately the quality of identifier names \cite{Li2020}, they fail to reveal the decision-making processes that developers use when choosing and comprehending those names \cite{Feitelson2022}. Understanding students' approaches to crafting and evaluating identifier names is critical, as it provides insight into how they prioritize semantic meaning, brevity, surrounding code, convention adherence, and other considerations. Thus, question \#19 examines how students choose identifier names, while question \#20 looks at how they make those names understandable to others.

Starting with question \#19, we elicit open-ended responses from participants on how they choose identifier names. A thematic analysis of responses yields the following five themes:
\begin{itemize}
    \item \textbf{Purpose-Driven.} This theme is dominant in the responses, appearing 63 times. It reflects participants' focus on the semantic role of a program element, including what it does, represents, stores, or returns when choosing a name. As one response noted, ``\textit{I think about what I want the variable to represent or the function/method is going to do.}'' Some participants also incorporated more technical information, such as data type or return values, into their naming decisions. For instance, one participant stated, ``\textit{For functions, I try to indicate return type and what the function does. For variables, I try to be descriptive in what the variable represents.}'' This theme aligns closely with the concept of semantic beacons, where familiar features in code provide cues to the program's purpose and behavior \cite{Wiedenbeck1986}. 
    
    \item \textbf{Clarity and Conciseness.} This theme appears 32 times, with participants emphasizing that identifier names should clearly communicate their meaning without being unnecessarily long, highlighting the trade-off between descriptiveness and brevity. One participant aimed to ``\textit{keep it as short and descriptive as possible,}'' while another described choosing ``\textit{the shortest thing that gets across the relevant information.}'' 

    \item \textbf{Contextual and Conventional Alignment.} Occurring 12 times, this theme describes students choosing names based on the surrounding programming context, including the assignment, project, domain, language, or existing naming patterns. For example, one participant stated, ``\textit{Usually its apparent, due to the nature of the problem (i.e., max, min, getMax) other times it may require clever word usage,}'' while another emphasized following ``\textit{the style of the language (dashes for Lisp, underscores for Python).}'' These responses indicate that naming choices are influenced by both the immediate context and broader naming conventions.
   
    \item \textbf{Comprehension and Memorability.} This theme appears 10 times and reflects participants choosing names that make code easier to understand and remember, either when revisiting it themselves or when it is read by others. One participant explained that names should ``\textit{not to be an eyesore for future reference or for future coders,}'' while another asked, ``\textit{if I look back will I know what I was doing?}'' 

    \item \textbf{No Articulated Strategy.}  Five responses did not articulate a clear approach to identifier naming. Some participants simply responded ``\textit{not sure,}'' while others relied on names or terminology provided in their assignments, such as ``\textit{I just use what I am given.}''
\end{itemize}

Finally, question \#20 examines the steps students take to ensure that the names they choose are self-explanatory and intuitive. A thematic analysis of the free-text responses identified the following seven themes:
\begin{itemize}
    \item \textbf{Context-Grounded Naming.} Appearing in 26 responses, this theme relates to participants choosing identifier names that communicate the purpose, function, or contextual role of a program element. Participants focused on making names descriptive enough that readers could infer an identifier's purpose and behavior without additional explanation. For example, one participant stated that names should ``\textit{accurately and clearly describe the entity's purpose or functionality,}'' while another explained that they ``\textit{observe what the code is trying to achieve and name based off of it.}''
       
    \item \textbf{Reader-Oriented Evaluation.} This theme, with 24 occurrences, captures participants evaluating identifier names by rereading their code or considering how understandable the names would be to another reader, including someone unfamiliar with the implementation. Techniques include self-review, tracing program behavior, revisiting names after some time, and deliberately adopting another reader's perspective. One participant explained, ``\textit{I do a self trace of the code and pretend i'm someone else reading it,}'' while another stated that they ``\textit{do go back though and think about what the variable/method is doing and rename accordingly.}''
    
    \item \textbf{Balancing Informativeness and Brevity.} In 21 responses, participants described identifier naming as a balance between providing enough descriptive information and keeping names concise. One student described choosing ``\textit{words that can describe the object clearly but in a short amount of characters,}'' while another aimed for names that were ``\textit{simple, short, but as descriptive as possible.}''

    \item \textbf{Supporting Documentation.} With 15 instances, this theme captures participants using comments to supplement identifier names and improve code comprehensibility. Some used comments when an identifier was not sufficiently self-explanatory, while others used them even when names were already clear. One participant stated that they ``\textit{leave comments that describe the purpose of any new identifier being made if it's purpose is not self-explanatory,}'' while another reported, ``\textit{I try to comment it thoroughly even if I have self-explanatory names.}''
       
    \item \textbf{Conventions and Linguistic Readability.} Occurring 14 times, this theme reflects participants' reliance on programming conventions and natural-language structures to make identifier names predictable and understandable. For example, one participant wrote, ``\textit{I use full words. I make functions start with a verb,}'' while another suggested imagining ``\textit{the line as an English sentence to see how well it flows.}''
       
    \item \textbf{External Validation and Assistance.} In 13 responses, participants sought  assistance from others to assess or improve identifier names. These sources included peers, friends, other developers, and AI tools like ChatGPT. For example, one participant mentioned ``\textit{peer review with people who don't know the code or what it does,}'' while another stated, ``\textit{ask chatgpt to suggest a better identifier name.}''
    
    \item \textbf{No Articulated Strategy.} Six participants lacked a process to ensure identifier names are understandable to others.    
\end{itemize}

\begin{tcolorbox}[top=0.5pt,bottom=0.5pt,left=1pt,right=1pt]
\textbf{RQ2 Summary.}
Participants mainly use context-based strategies, such as reviewing surrounding code and comments, to interpret unclear identifier names. Practices around including type information in names vary. Single-character identifiers were common for loop counters due to educational convention and efficiency, but less frequently used outside loop contexts. Finally, when choosing and evaluating identifier names, participants prioritize semantic meaning, clarity, and brevity, often balancing informativeness with conciseness and considering the reader's perspective.
\end{tcolorbox}

\section{Discussion}
\label{sec:discussion}

This study builds on prior research on identifier naming education by providing students' perspectives on instructional practices. Educators generally expect students to learn naming by examples and rarely grade it \cite{vanderWerf2024,vanderWerf2022}, and MOOCs emphasize syntax and conventions over meaning \cite{VanDerWerf2023}. Our participants reflect this trend; 76.36\% were required to follow naming conventions at least occasionally, but only 11.82\% received frequent feedback on name quality. Conventions often focus on stylistic consistency rather than the clarity and context-specific meaning that effective identifier names require \cite{Hst2009,Deissenboeck2006}. Thus, students follow naming rules but rarely learn whether their names are effective, despite evidence that feedback improves naming skills \cite{Nascimento2020,Glassman2015}. 

Prior work also shows that educators observed relatively few naming difficulties among students and may interpret this as a sign that naming is not challenging \cite{vanderWerf2024}. While we observe a similar pattern, with 72.73\% of participants never or rarely asking instructors about naming, our findings also show that participants who reported more emphasis ($\rho_s = 0.367$) and feedback ($\rho_s = 0.405$) on identifier naming also reported seeking help more often. Although our data cannot confirm the direction of this relationship, the lack of student questions may reflect the instructional context rather than mastery of naming.

Participants' low help-seeking also shows up in how they handle unclear names. Instead of asking for clarification, most participants interpret such names through surrounding code and comments; prior research shows that reliance on comments is more typical of novices than of professionals \cite{Salviulo2014}. However, this approach is risky when names are misleading, as misleading names can hinder comprehension more than meaningless ones \cite{Avidan2017}, and students rarely detect them \cite{vanderWerf2024c}. Thus, their self-reliance may sometimes mislead them when seeking assistance would be a better alternative. Consistent with prior studies \cite{vanderWerf2024,vanderWerf2022,VanDerWerf2023}, we find that instruction affects students’ naming choices, such as using single letters in loops and type names. However, the 24.55\% who use single letters in other contexts is concerning, as vague names can confuse less-experienced readers \cite{Lawrie2006}. Finally, participants aim to balance descriptiveness and brevity, aligning with established naming models \cite{Feitelson2022}.

\subsection{Practical Implications for Stakeholders}
\begin{itemize}
    \item \textbf{Educators.} Our findings show that identifier naming is recognized as important, but its semantic and linguistic aspects are not consistently taught or reinforced. Computing education should formalize identifier naming as a learning objective instead of having students learn it solely through examples. Our work highlights opportunities to improve how identifier naming is taught and reinforced. 
    \begin{itemize}
        \item Since participants reported receiving limited feedback on name quality, educators could incorporate naming criteria into grading rubrics that assess whether a name accurately communicates the program element's purpose, follows appropriate linguistic patterns, and avoids ambiguity. Linters can automatically reinforce naming conventions, such as casing, length, or prohibited names, allowing educators to focus on providing feedback about meaning and context.  This combined approach offers explicit, meaningful feedback on naming decisions in programming assignments without adding significant curriculum time.
        \item Because participants frequently cite classroom convention when justifying their naming choices, educators should ensure lecture examples and starter code align with best practices in naming conventions. This includes considering the effects of short identifier names, abbreviations, acronyms, grammar patterns, and linguistic anti-patterns \cite{Lawrie2006,Scanniello2013,Hofmeister2019,Newman2020,Arnaoudova2015,scanl_identifier_name_structure_catalogue}.
        \item With 80 of 110 participants rarely or never seeking instructor guidance about identifier names, educators should not rely on students raising the topic themselves. Instead, they should proactively incorporate assignments focused on naming. This approach ensures students actively learn about, work on, and seek feedback on identifier names. Asking students to justify or critique names encourages critical thinking and creates an opportunity to discuss naming conventions, best practices, and strategies. 
        \item Participants noted that their name choices are often based on how understandable their code will be to others. Educators should teach naming as a reader-focused activity and encourage peer reviews. For example, students could be asked to infer the purpose of program elements from their names and compare their interpretations with the author's intended meaning. By critiquing and discussing identifier choices, students can better understand how names can influence how code is perceived and interpreted.
        \item Some participants reported using AI tools like ChatGPT for naming guidance, such as for coding standards (Q7), unclear names (Q12), and name validation (Q20). As participants seldom seek instructor help, these tools may help fill the gap. However, educators should teach students to critically assess AI-generated names, as they may not always be high-quality or context-appropriate \cite{echtkov2025,Nazari2024,Larsen2025}.
        \item While more challenging to implement, faculty teaching programming courses should present identifier naming conventions consistently across all classes. This uniformity reinforces best practices and reduces confusion among students about acceptable naming strategies and quality.  
    \end{itemize}
    \item \textbf{Researchers.} Our findings suggest that identifier naming should be studied as a software linguistic skill. Future research could examine whether teaching these linguistic skills improves students' naming and code understanding. Studies can compare teaching semantic and linguistic naming against solely focusing on adherence to coding conventions.
    \item \textbf{Tool Builders.} The research community has developed various tools for analyzing and improving identifier names, but these are primarily aimed at research and professionals \cite{Peruma2021,Newman2025,AlMadi2022,Allamanis2015,Mastropaolo2023}. They are typically evaluated on open-source projects using accuracy-oriented metrics rather than with learners, and they are not built around learning goals, novice usability, or explanatory feedback. Education-focused tools are limited \cite{Nascimento2020,Glassman2015}, and beyond LLMs such as ChatGPT, our participants did not report using tools for identifier naming. This creates an opportunity for tool builders to adapt existing tools for classrooms by giving actionable feedback, aligning with course material, and evaluating them on learning outcomes rather than accuracy alone. AI coding assistants would also better serve students if they explained their naming suggestions rather than only producing names.
\end{itemize}

\section{Threats to Validity}
\label{sec:limitations}
Our convenience sampling at a single institution limits the generalizability of our findings. Although participants represented different academic standings, disciplines, and experience levels, the sample may not represent students at other institutions. Differences in curricula, instructional practices, and assessment policies across institutions may influence students' identifier naming experiences and practices. However, this approach aligns with prior studies, which often recruit from a single institution \cite{Sharif2010,Scanniello2013,Beniamini2017,Cheng2024}. Additionally, voluntary participation may introduce selection bias, as students interested in programming practices may have been more likely to participate.

Another potential threat arises from participants interpreting survey questions differently. To mitigate this risk, we administered the survey synchronously, either in person or via video conferencing, enabling real-time clarification. Additionally, reliance on self-reported data can introduce reporting bias, as participants may overstate or understate their experiences, and we cannot independently verify their claims. 

Although single- and multiple-choice questions may limit participants’ ability to fully express their views, the answer options were grounded in existing literature. To further mitigate this limitation, we provided a free-text option labeled ``Other'' where appropriate. To minimize subjectivity in analyzing open-ended responses, two authors independently coded the data and then collaborated to finalize the themes. However, some free-text responses were brief, limiting interpretation and making these findings more exploratory than comprehensive. Additionally, the lack of follow-up interviews limited our ability to gain deeper insight into certain responses.  

While the survey was designed to capture key aspects of students’ identifier naming practices and experiences, it may not capture all aspects of this topic. Hence, certain practices, challenges, or contextual factors may have been overlooked, leaving educators and other stakeholders without some key insights to improve instruction or develop support tools.

\section{Conclusion}
\label{sec:conclusion}
Identifier names play a vital role in program comprehension, and poor naming can hinder developers' ability to understand and maintain code. Therefore, introducing appropriate naming practices early in computing education is important.

In this study, we examine how identifier naming is taught and reinforced in computing education and how students reason about their naming decisions. Through a mixed-methods survey of 110 university students, we found that instructors usually emphasize identifier naming, but feedback on name quality is less common. To understand unclear identifiers, students mainly rely on surrounding code and comments, while their use of type information and single-character names varied by context. When choosing names, students emphasized semantic meaning, clarity, and conciseness, with some considering how understandable names are to others.

Our findings highlight the need to move beyond teaching naming conventions toward developing students' ability to construct, evaluate, and justify meaningful identifier names through explicit instruction, targeted feedback, and reflective naming activities.
Future work can expand on this study by exploring these naming practices across multiple institutions and comparing students' self-reported strategies with the identifier names they actually use in their code.

\vspace{0.3mm}
\noindent {\textbf{Data Availability:}} Study artifacts are available at: \cite{ArtifactPackage}.

\bibliographystyle{ieeetr}
\bibliography{references}

\end{document}